\documentclass[ASNA,twocolumn]{USG} 
\usepackage{anyfontsize} %

\usepackage{colortbl}
\usepackage{xcolor}
\usepackage{dblfloatfix}
\usepackage{placeins}
\usepackage{steinmetz}
\graphicspath{{./images/}{./}}
\articletype{RESEARCH ARTICLE}%

\received{}
\revised{}
\accepted{}
\journal{}
\volume{0}
\copyyear{2026}
\startpage{1}
\articledoi{}

\begin{document}
\raggedbottom

\title{Physics-Informed Electron-Probe Metrology for Quantitative Performance Assessment in Scanning Electron Microscopy}
\transtitle{Physics-Informed Electron-Probe Metrology for Quantitative Performance Assessment in Scanning Electron Microscopy}

\author[1]{Kevin Mogere Nyaburi}[][\textsuperscript{\ensuremath{\dagger}}]
\author[1]{Surya Kamal}[https://orcid.org/0000-0002-5059-2679][\textsuperscript{\ensuremath{\dagger}}]

\author[1]{Harshkumar Prajapati}
\author[1]{Richard K. Hailstone}

\authormark{Nyaburi \& Kamal \textsc{et al.}}

\titlemark{Physics-Informed Electron-Probe Metrology for Quantitative Performance Assessment in Scanning Electron Microscopy}

\address[1]{%
\orgdiv{Chester F. Carlson Center for Imaging Science, }%
\orgname{Rochester Institute of Technology, }%
\orgaddress{54 Lomb Memorial Drive,
\city{Rochester, }
\state{New York, }
\country{USA}}%
\par\smallskip
\noindent
\textsuperscript{\ensuremath{\dagger}}%
Kevin Mogere Nyaburi and Surya Kamal contributed equally to this work.
}

\corres{Kevin Mogere Nyaburi (\email{mm5111@rit.edu}) ~|~ Surya Kamal (\email{skcis@rit.edu})}


\fundingInfo{No external grant funding was received specifically for this work.}

\keywords{Scanning Electron Microscopy | Electron-Probe Metrology | Backscattered Electron Imaging | Inverse Reconstruction | Zernike Moments}


\abstract[ABSTRACT]{Scanning electron microscope (SEM) performance is
commonly assessed through image sharpness, resolution, or a characteristic
probe diameter, yet these scalar measures do not specify how incident
electron current is distributed across the specimen. Here, we develop a
physics-informed framework for reconstructing two-dimensional electron-probe
intensity from conventional backscattered-electron images. Monte Carlo
electron-transport simulations supply specimen-specific reference responses,
enabling constrained inverse reconstruction without prescribing a Gaussian
probe. Experimental estimates are compared with alternative deconvolution
methods and first-order electron-optical predictions. Five reconstructed
probes exhibit distinct current localization, elongation, and peripheral
structure, quantified through fractional-current containment, grouped
Zernike intensity moments, and core-to-total centroid displacements of
0.12--4.69~nm. The grouped moments characterize spatial morphology, while
a signed directional indicator distinguishes asymmetric probes related by
a $180^\circ$ rotation. Comparisons of reconstructed, rotated, and
Gaussian probe models in a three-nanoparticle region reveal different
predictions of signal overlap and peripheral contrast. Two-dimensional
isointensity contours and spatial residuals show where these image
morphologies differ. The framework provides microscopists with quantitative,
interpretable information about probe-current delivery that complements
conventional width-based SEM performance assessment.}




\maketitle

\section{Introduction}
\label{sec:introduction}

A scanning electron microscope (SEM) is often assessed through a simple
question: how small a feature can it resolve? In everyday microscopy,
operators judge focus and stigmation from image appearance, compare
instrument performance through nominal resolution, and use image
sharpness or a characteristic probe diameter as a practical indicator
of imaging quality. These measures are useful, but they do not answer
a different and equally important question: \emph{how does the electron
probe actually deliver current to the specimen?} Two probes with similar
reported widths can concentrate markedly different fractions of their
current in the central peak, spread that current preferentially along
a particular direction, or produce asymmetric peripheral tails. Such
differences can modify the signal excited in neighboring specimen
regions even when a conventional beam-width measurement changes little.
For microscopists seeking reproducible imaging conditions, the spatial
distribution of incident current is therefore a physical quantity of
interest in its own right.

The distinction between \emph{image performance} and \emph{probe
formation} is fundamental. An SEM image is the outcome of the incident
probe interacting with a particular specimen, followed by signal
collection, sampling, and noise \cite{GoldsteinEtAl2018SEM}. Image sharpness is consequently not
an intrinsic property of the electron-optical column alone. Established
sharpness measurements and standardized procedures provide important,
reproducible image-level comparisons
\cite{PostekVladar1998,VladarPostekDavidson1998,ISO24597,
BrostromMolhave2022}. More recently, Yang \textit{et al.} established a
Monte Carlo-based conversion between sharpness and resolution for
secondary-electron images using the Rayleigh and Rose criteria
\cite{YangZouDing2026}. Such developments advance the physical
interpretation of recorded images. Their endpoint, however, is a
scalar characterization of image quality or resolution rather than
the two-dimensional spatial distribution of current arriving at the
specimen.

A complementary description begins with the electron probe itself.
Electron-optical estimates combine source brightness, diffraction,
and lens-aberration contributions to determine a characteristic probe
scale; they are indispensable for optical design and selecting operating
conditions. Nevertheless, a width does not uniquely specify a general
probe-intensity distribution. Wave-optical analyses demonstrate how
probe formation can produce spatial structure extending beyond an
idealized symmetric core \cite{KamalHailstone2022,KamalZhouGong2024}.
The need to describe electron-beam shape and intensity, in addition
to a best-focus diameter, has likewise been emphasized in discussions
of the physical limits of SEM resolution \cite{vladar2023limits}.
Crucially, this does not diminish the usefulness of conventional beam
sizes: it identifies the information a single size necessarily leaves
undetermined.

Recovering probe information from SEM images is not new. Studies by
Lifshin and co-workers developed probe-informed image restoration
\cite{LifshinKandelMoore2014,Lifshin2017Software}; Zotta \textit{et al.}
reported experimental determination and applications of the SEM
point-spread function, including the visualization of probe structure
\cite{ZottaNevinsHailstoneLifshin2018}. Later work investigated
sensitivity to the nanoparticle-based reconstruction parameters
\cite{NevinsQuoiHailstoneLifshin2019}, while Cho \textit{et al.}
used beam-kernel estimation for automatic SEM optimization
\cite{ChoEtAl2024}. Experimentally estimated SEM probe intensities
have also been used in defocus-based phase retrieval
\cite{KamalNyaburiHailstone2026}. These advances establish the
feasibility and utility of probe recovery. The opportunity addressed
here is to connect a physically constrained \emph{full two-dimensional
probe estimate} to an intuitive, quantitative description of current
localization and directional structure, then examine how those
features influence the spatial appearance of an image from a
separate nanoparticle region.

A central obstacle is that the experimentally recorded image cannot
be separated into probe and specimen contributions using the specimen's
geometrical outline alone. Backscattered-electron (BSE) contrast from
a gold nanoparticle, for example, depends on electron trajectories
through the particle and its supporting material, and on which exiting
electrons contribute to the detected signal. Even an independently
measured, atomically resolved description of the particle's geometry
would not by itself give the BSE image that a point-like incident probe
would produce at the operating voltage. This missing reference is
addressed through Monte Carlo electron-transport modeling: a simulated
near-point-probe image provides an estimate of the \emph{specimen-dependent
BSE response}, so that the additional spatial broadening in the
experimental image can be attributed to an unknown probe distribution
within a specified image-formation model. The simulated response is
not an experimental ground truth; its accuracy remains conditional
on specimen geometry, electron-transport physics, and detection
assumptions \cite{DrouinEtAl2007CASINO,
ZottaNevinsHailstoneLifshin2018,YangZouDing2026}.

Here, we develop and evaluate a physics-informed framework for
\emph{distribution-based SEM probe metrology}. Conventional BSE images
of Au nanoparticles are paired with specimen-specific Monte Carlo
references to reconstruct the normalized two-dimensional probe-current
distribution. We compare Generalized Regularized Inverse Probe
Reconstruction (GRIP) with alternative deconvolution approaches and
assess the physical scale of the estimates using first-order
electron-optical theory. We then move beyond reconstruction to
quantify \emph{where} the current is localized through 50\%, 80\%, and
95\% current-containment regions, \emph{how} its morphology varies
through grouped Zernike intensity moments, and \emph{which way}
peripheral current is biased relative to the concentrated core through
a centroid-displacement measure. Finally, a separate three-nanoparticle region permits a spatial
comparison between the GRIP-associated, $180^\circ$-rotated, and
principal-axis Gaussian forward images. This sequence distinguishes
physical plausibility, morphological interpretation, and the observed
image-forming consequences of the chosen spatial probe models. The objective is not to redefine SEM resolution
or infer a unique lens fault from probe intensity, but to give the
practicing microscopist a more informative description of the
probe-forming state than a single beam-width number can provide.

\section{Physical Basis of Electron-Probe Intensity Reconstruction}
\label{sec:framework}

\begin{figure*}[!t]
    \centering
    \includegraphics[width=\textwidth]{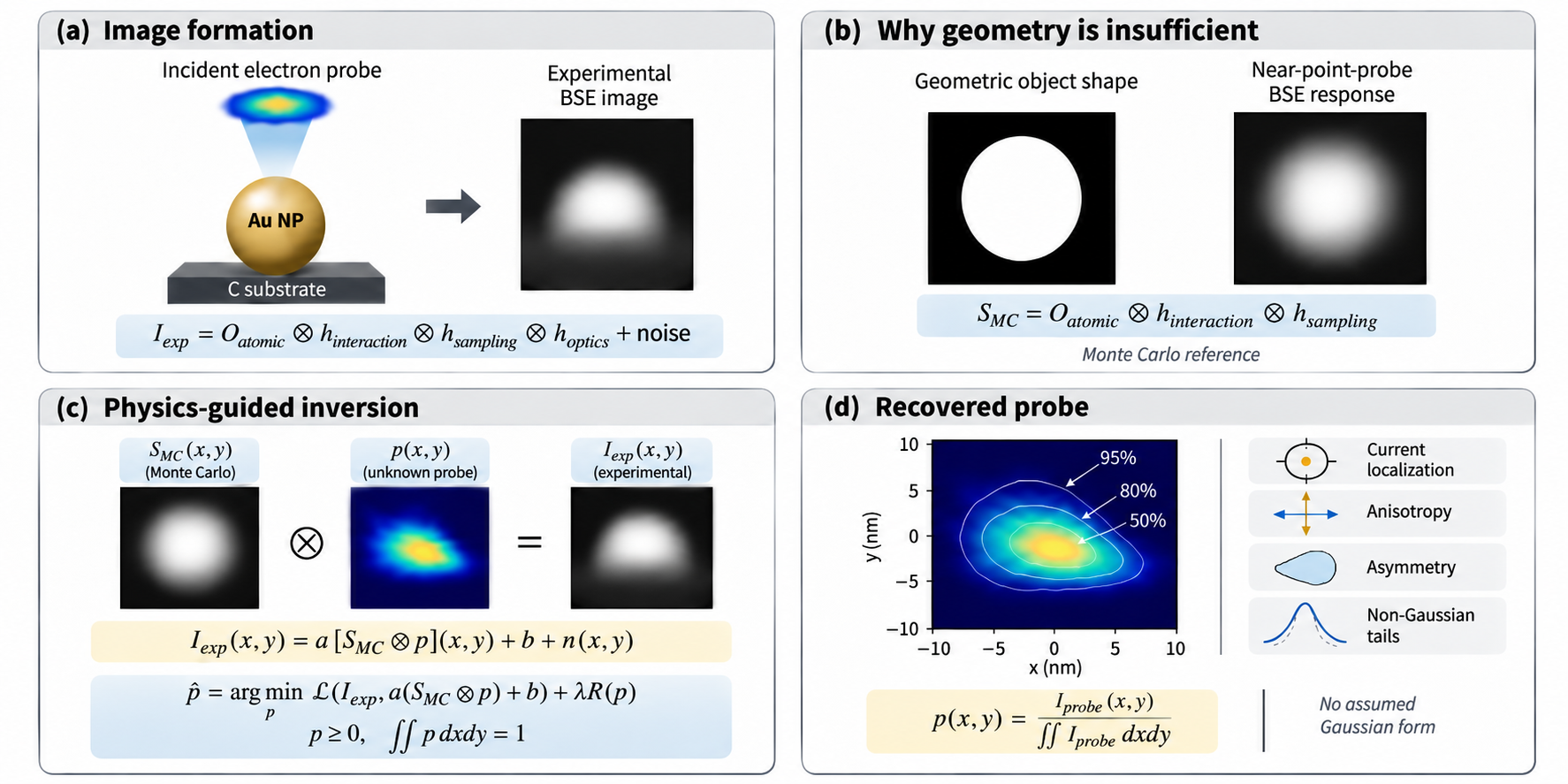}
    \caption{\textbf{Physical basis of two-dimensional electron-probe
    metrology from SEM images.}
    \textbf{(a)} The measured backscattered-electron (BSE) image
    combines the spatial distribution of incident probe current with
    electron--specimen interactions and signal acquisition.
    \textbf{(b)} A nanoparticle's geometrical outline is not its ideal
    BSE image. Monte Carlo electron transport calculates the
    specimen-specific BSE response to a sufficiently narrow incident
    probe; this modeled reference accounts for material-dependent
    signal formation that is absent from a geometrical mask.
    \textbf{(c)} Under a locally linear and shift-invariant approximation,
    the measured image is modeled by convolution of the simulated BSE
    reference with an unknown, nonnegative two-dimensional probe
    distribution, followed by acquisition sampling and noise. A
    constrained inverse reconstruction estimates that distribution.
    \textbf{(d)} The resulting current map, rather than a single beam
    diameter, can be assessed through current-containment regions
    and complementary measures of spatial morphology and directional
    current bias. Monte Carlo simulation supplies a model-based
    specimen response, not an independently measured probe ground truth.}
    \label{fig:fig1}
\end{figure*}

\subsection{Separating Probe Formation from Specimen-Dependent Signal Generation}
\label{sec:framework-formation}

The rationale of the method is to separate two contributions to
conventional SEM image formation that are superimposed in the measured
signal (Figure~\ref{fig:fig1}a). The electron-optical column forms a
finite transverse probe-current distribution at the specimen. At each
scan position, that distribution excites backscattered electrons through
material-dependent scattering within the specimen; the detector then
records a weighted part of the emitted signal. Probe formation and
specimen response are distinct physical processes even though their
effects are coupled in the image.

For Au nanoparticles on a carbon film, the BSE image of an ideally
localized incident beam would still not coincide with a binary
particle silhouette (Figure~\ref{fig:fig1}b). Incident electrons
undergo scattering and energy loss within both materials; the
probability that an electron exits the specimen and contributes to the
signal depends on the beam's incidence position relative to the
particle's three-dimensional geometry. A geometric mask therefore
does not furnish the correct reference for isolating probe-induced
broadening. More detailed independent structural characterization
could constrain the specimen model, but even an atomic-resolution
structural image would not directly measure the ideal BSE response
under the chosen accelerating voltage and collection conditions.

\subsection{Monte Carlo Reference for Near-Point-Probe BSE Imaging}
\label{sec:framework-mc}

We instead represent the specimen response by
$S_{\mathrm{MC}}(x,y)$: the expected BSE image obtained by scanning a
sufficiently narrow incident probe over the modeled specimen. Monte
Carlo transport samples electron trajectories and scattering events
for each beam position, allowing the BSE signal to depend on the
particle, substrate, incident energy, and modeled collection
conditions \cite{DrouinEtAl2007CASINO}. In the present study the
reference is generated using CASINO with a nominal incident-probe
width of approximately $0.1~\mathrm{nm}$, substantially smaller
than the experimental probe scales of interest. Thus,
$S_{\mathrm{MC}}$ approximates the specimen's response to
point-localized electron illumination; it is \emph{not} the
experimental electron-probe profile and does not impose a Gaussian
form on the unknown probe.

This construction replaces an otherwise unavailable \emph{signal
reference}, not an experimental measurement of absolute truth. Its
reliability depends on the assumed nanoparticle size and shape,
support-film properties, scattering model, and representation of the
BSE detection process. A non-negligible finite width of the
simulated incident probe would need to be included in the forward
model. Likewise, detector weighting or specimen-specific contrast
not represented adequately by the simulation can be transferred
spuriously into the reconstructed probe. The required input is
therefore a sufficiently accurate \emph{specimen-and-signal response},
not a particular Monte Carlo code or an atomically resolved image of
the specimen \cite{ZottaNevinsHailstoneLifshin2018,
NevinsQuoiHailstoneLifshin2019,YangZouDing2026}.

\subsection{Forward Model and Physical Constraints}
\label{sec:framework-forward}

Let $p(x,y)$ be the transverse distribution of \emph{incident
current} at the specimen plane, normalized independently of its
total magnitude:
\begin{equation}
\label{eq:probe-normalization}
p(x,y)\geq 0,\qquad
\iint_{\mathbb R^2}p(x,y)\,\mathrm{d}x\,\mathrm{d}y=1.
\end{equation}
Under conditions where the expected BSE yield is linear in incident
electron number, the specimen does not change during acquisition,
and the probe shape is approximately shift-invariant over the
analyzed field, each infinitesimal portion of the incident current
produces a weighted, translated version of $S_{\mathrm{MC}}$.
With a consistent definition of the probe-kernel orientation,
this superposition gives
\begin{equation}
\label{eq:sem-forward-continuous}
I_{\mathrm{exp}}(x,y)
=a\,[S_{\mathrm{MC}}\otimes p](x,y)+b+n(x,y),
\end{equation}
where $\otimes$ denotes two-dimensional convolution, $a$ is the
signal gain, $b$ is a background offset, and $n$ collects measurement
noise and residual model discrepancy. Including the acquisition
operator $\mathcal S$ for pixel integration and sampling gives the
discrete model used in the reconstruction:
\begin{equation}
\label{eq:sem-forward-discrete}
I_{\mathrm{exp}}[i,j]
=a\,\mathcal S\!\left\{S_{\mathrm{MC}}\otimes p\right\}[i,j]
+b+n[i,j].
\end{equation}
The convolution relation is an approximation to the expected BSE
signal, not a statement that the complete SEM imaging process is
universally linear and shift-invariant. Charging, contamination,
beam-induced changes, drift, scan distortion, and spatially varying
collection efficiency can violate its assumptions. Under such
conditions, the inferred kernel may incorporate unmodeled image
formation effects and must be described as an \emph{effective
image-forming distribution} rather than an unqualified measurement
of the incident probe. Absolute current is also not determined by
the unit-current normalization; it requires independent calibration.

\subsection{Inverse Reconstruction and the Metrological Endpoint}
\label{sec:framework-inverse}

Once $S_{\mathrm{MC}}$ is specified, recovery of $p$ becomes an
inverse problem (Figure~\ref{fig:fig1}c). Direct inversion is not
generally stable: spatial frequencies suppressed by the specimen
response are poorly constrained, while counting noise and mismatch
between the simulated and experimental signals can be amplified \cite{BerteroBoccacci1998Inverse}. The physical requirements are therefore a nonnegative, normalized
probe, a consistent acquisition model, and regularization that
stabilizes the inversion without enforcing a prescribed intensity
shape. For background-corrected data $g=I_{\mathrm{exp}}-b$, a
representative constrained formulation is
\begin{equation}
\label{eq:sem-inverse-general}
\begin{aligned}
(\widehat p,\widehat a)=
\underset{\substack{p\geq0,\;\sum p_{ij}=1\\a\geq0}}
{\arg\min}\; &
\mathcal L\!\left(g,a\,\mathcal K p\right)
+\lambda\,\mathcal R(p),\\
&\mathcal Kp=\mathcal S\{S_{\mathrm{MC}}\otimes p\},
\end{aligned}
\end{equation}
where $\mathcal L$ measures agreement with the experimental image
and $\mathcal R$ encodes regularity. This expression states the
general inverse principle; it is not the common objective minimized
by all reconstruction algorithms. Section~\ref{sec:experimental_validation}
gives the explicit second-order total generalized variation (TGV)
formulation used by GRIP and compares it with alternative kernel
estimates.

The desired result is not an artificially sharpened image but a
physically interpretable, normalized two-dimensional probe-current
map (Figure~\ref{fig:fig1}d). Its characteristic dimensions can be
compared with first-order electron-optical expectations, although
agreement in width alone cannot establish the accuracy of a
non-Gaussian distribution. Retaining the full map then permits the
current-containment, grouped Zernike, and core-to-total displacement
measurements developed in Section~\ref{sec:performance_diagnostics}.
Section~\ref{sec:predictive_validation} then compares the spatial
BSE appearances associated with the recovered and simplified probe
models in a separate nanoparticle region. This distinguishes
physical consistency, quantitative morphological description,
and model-dependent image formation without presupposing a fully
calibrated out-of-sample accuracy result.

\section{Experimental Reconstruction and Physical Validation}
\label{sec:experimental_validation}

\subsection{Experimental and Computational Methodology}
\label{subsec:experimental_methodology}

The framework in Section~\ref{sec:framework} separates the modeled
specimen-dependent BSE response from broadening attributed to the
incident probe. We implement that model using experimental Au-nanoparticle
images and near-point-probe Monte Carlo references, then compare
regularized and conventional inverse reconstructions on a common
specimen-plane sampling grid.

The specimen consisted of well-separated gold (Au) nanoparticles
with a nominal diameter of $28.5~\mathrm{nm}$ and a narrow size
distribution, supported on a thin carbon film on a transmission
electron microscopy grid. The Au--C contrast and particle separation
provide isolated, spatially localized BSE features for probe
estimation. Images were acquired using a TESCAN MIRA3 SEM with a
Schottky field-emission source at an accelerating voltage of
$20~\mathrm{kV}$. Each $2048\times2048$-pixel image covered a
$2.048\times2.048~\mu\mathrm{m}^{2}$ field of view, corresponding
to $1~\mathrm{nm}$ specimen-plane sampling. The acquired intensity
contains statistical fluctuations from electron irradiation, BSE
signal formation, and detection, in addition to any spatial
broadening introduced by the probe.

The reference response $S_{\mathrm{MC}}$ was computed using CASINO
\cite{DrouinEtAl2007CASINO} for the specified particle geometry
and carbon support, with a nominally aberration-free incident probe
of approximately $0.1~\mathrm{nm}$ width. This reference probe is
substantially narrower than the reconstructed distributions, so the
simulated image approximates the specimen-dependent BSE response to
a point-like incident beam. Experimental and simulated images were
brought onto a common spatial grid, with their relative registration,
sampling, and intensity scale accounted for in the inverse analysis.
The interpretation of the recovered kernel depends on the fidelity
of the simulated specimen and detector response; the framework
itself is not specific to CASINO.

Over the analyzed field, image formation is approximated as a
locally linear, shift-invariant convolution of $S_{\mathrm{MC}}$
with the unknown two-dimensional probe-intensity distribution,
followed by sampling and measurement noise
[Eq.~\eqref{eq:sem-forward-discrete}]. This reduces probe metrology
to a specimen-response-informed inverse problem: recovering the spatial
distribution of incident current, rather than merely sharpening the
recorded nanoparticle image. We evaluate four inversion approaches
below to establish how strongly that estimate depends on the
reconstruction method.

\subsection{Evaluation of Electron-Probe Reconstruction Methods}
\label{subsec:reconstruction_comparison}

We compare our proposed Generalized Regularized Inverse Probe Reconstruction
(GRIP) with Richardson--Lucy (RL), Wiener, and a Gaussian-constrained
kernel-estimation approach motivated by Cho \textit{et al.}
\cite{ChoEtAl2024}. The comparison uses the same experimental BSE
information and simulated specimen reference. Its purpose is not
to rank deconvolution methods universally, but to assess their
consequences for physical probe metrology: a fixed SEM operating
state produces a single incident probe, whereas different inverse
assumptions may yield markedly different estimates of that probe.
For conciseness, let $\mathcal K p=\mathcal S\{S_{\mathrm{MC}}\otimes p\}$
denote the sampled forward model, $g$ the registered,
background-corrected experimental BSE image, and $y$ its
appropriately intensity-scaled version for conventional
inverse filtering.

\subsubsection{Generalized Regularized Inverse Probe Reconstruction (GRIP)}

GRIP estimates the nonnegative probe-current fractions $p[i,j]$
directly, subject to $\sum_{i,j}p[i,j]=1$, without imposing an
analytical intensity profile. To suppress noise amplification
while preserving spatially varying structure, it combines a
quadratic image-fidelity term with second-order total generalized
variation (TGV) regularization \cite{BrediesKunischPock2010}.
The normalized probe, unrestricted auxiliary vector field $\mathbf v$,
and nonnegative signal gain $a$ are estimated jointly:
\begin{equation}
\label{eq:sem-inverse-tgv}
\begin{aligned}
&(\widehat p,\widehat{\mathbf v},\widehat a)
=\underset{\substack{p\geq0,\;\sum_{i,j}p[i,j]=1\\
                       a\geq0,\;\mathbf v\in\mathbb R^{2N_p}}}{\arg\min}
\Bigg\{\frac{\|a\mathcal Kp-g\|_2^2}{2N}\\
&\quad+\alpha_1\|\nabla p-\mathbf v\|_{2,1}
+\alpha_0\|\mathcal E\mathbf v\|_{F,1}
+\frac{\lambda_c}{2}\|\mathbf c(p)\|_2^2\Bigg\}.
\end{aligned}
\end{equation}
Here $N$ is the number of experimental image pixels, $N_p$ is
the number of probe-grid pixels, $\nabla$ is the discrete gradient,
$\mathcal E$ is the symmetrized gradient, and the two
mixed norms sum the Euclidean and Frobenius magnitudes over the
probe grid. The TGV weights $\alpha_1$ and $\alpha_0$ regulate
spatial structure; $\mathbf c(p)$ denotes the displacement of the
current centroid from the reconstruction center, weighted by
$\lambda_c$. Nonnegativity and unit-current normalization make
the estimate physically admissible, while the gain removes its
scale ambiguity with the BSE response. The quadratic fidelity
term is a reconstruction choice, not an assertion that the
underlying counting noise is strictly Gaussian. Iterations are stopped when the relative changes in $p$, $\mathbf v$,
and $a$ are each below $0.1\%$; an additional stopping condition
is applied when the relative residual improves by no more than
$0.1\%$ between successive gain updates. These numerical stopping
criteria are not measures of reconstruction uncertainty.

\subsubsection{Richardson--Lucy Deconvolution}

RL \cite{Richardson1972,Lucy1974} performs multiplicative inversion under a Poisson observation
model. With a nonnegative initial probe, each iteration compares
the measured and predicted images and backprojects their ratio:
\begin{equation}
\label{eq:rl_comparison}
 p^{(k+1)}=p^{(k)}\odot
 \frac{\mathcal K^{*}\!\left[y/(\mathcal Kp^{(k)}+\varepsilon)\right]}
 {\mathcal K^{*}\mathbf 1},
\end{equation}
where $\mathcal K^{*}$ is the adjoint (backprojection) operator,
$\mathbf 1$ is an all-ones image on the measurement grid, and
$\odot$ and the division are elementwise. The factor
$\mathcal K^{*}\mathbf 1$ corrects for the position-dependent
sensitivity of the forward operator; $\varepsilon>0$ stabilizes
small predicted counts. Although nonnegativity is preserved, the recovered
probe may depend strongly on the iteration stopping criterion
and measurement noise.

\subsubsection{Wiener Deconvolution}

Wiener filtering performs regularized inversion in the Fourier
domain, balancing recovery of suppressed spatial frequencies
against amplification of noise. For the effective reference
transfer function $H(\mathbf k)$ and observed spectrum
$Y(\mathbf k)$, the estimate takes the form
\begin{equation}
\label{eq:wiener_comparison}
 \widehat P_{\mathrm W}(\mathbf k)=
 \frac{H^{*}(\mathbf k)Y(\mathbf k)}
 {|H(\mathbf k)|^2+\Gamma(\mathbf k)},
\end{equation}
where $\Gamma(\mathbf k)$ represents the spectral
noise-to-signal regularization. Frequencies strongly attenuated
by the reference remain poorly constrained, and the result
depends on the adopted spectral regularization. The filter
does not intrinsically enforce a nonnegative, unit-current
probe distribution.

\subsubsection{Gaussian-Constrained Kernel Estimation (Cho \textit{et al.})}

Cho \textit{et al.} introduced a Gaussian-kernel blind-deconvolution
framework for automated SEM beam optimization using through-focus
images \cite{ChoEtAl2024}. For the present comparison using a known
Monte Carlo specimen reference, the relevant modeling restriction
is the elliptical Gaussian kernel,

\begin{equation}
\label{eq:cho_comparison}
 p_{\boldsymbol\Sigma}(\mathbf r)=
 \frac{\exp\!\left[-\frac12
 (\mathbf r-\boldsymbol\mu)^{\mathsf T}
 \boldsymbol\Sigma^{-1}(\mathbf r-\boldsymbol\mu)\right]}
 {2\pi\sqrt{\det\boldsymbol\Sigma}},
\end{equation}
where $\boldsymbol\mu$ specifies the center and the
positive-definite covariance matrix $\boldsymbol\Sigma$ determines
width and orientation. This model describes elliptical broadening
compactly but cannot independently represent irregular lobes or
asymmetric tails. Its use with a fixed simulated reference is a
Gaussian-constrained comparison motivated by Cho \textit{et al.},
not a reproduction of their full focus-sweep blind-deconvolution
workflow.

\begin{figure*}[!t]
    \centering
    \includegraphics[width=\textwidth]{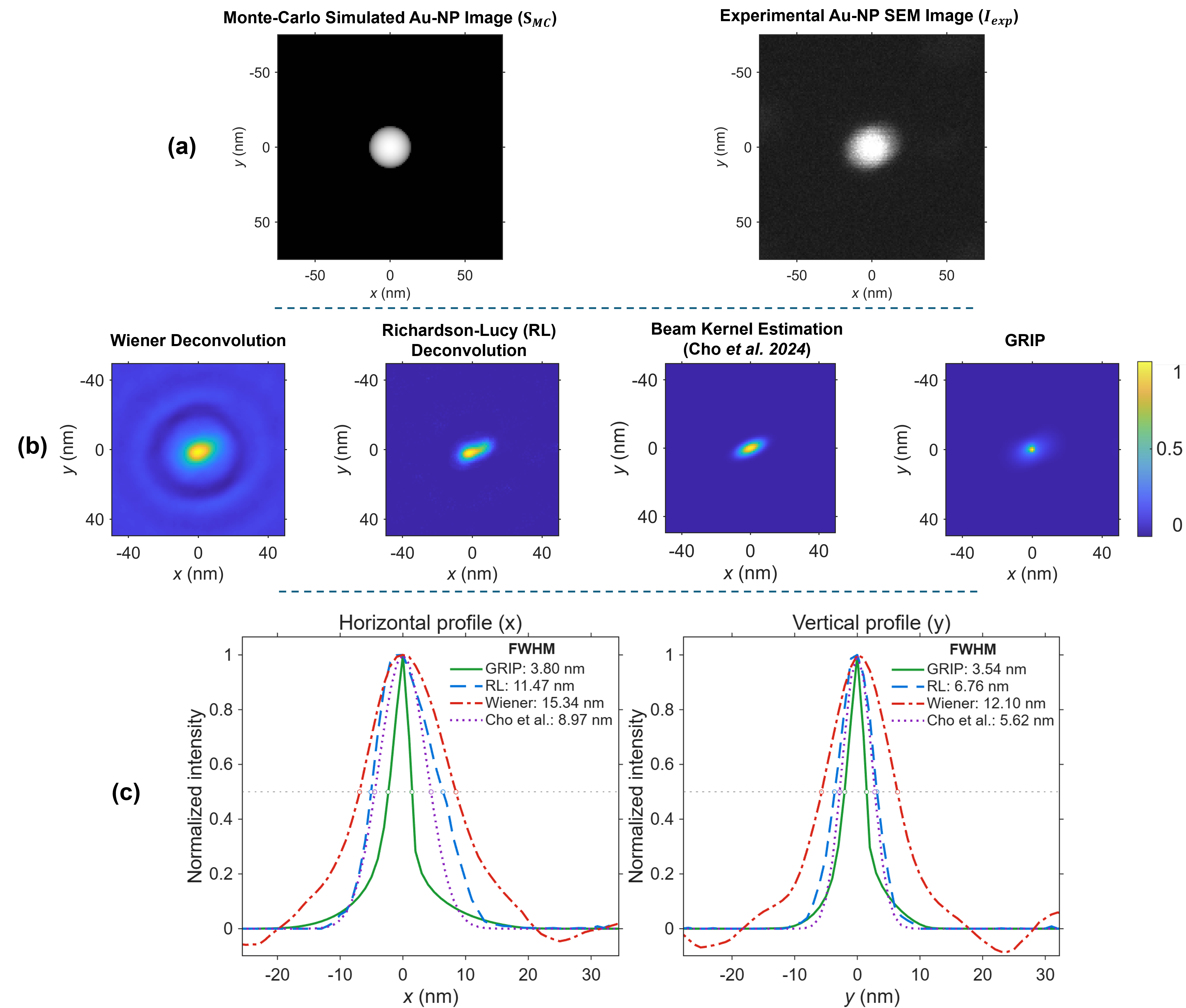}
    \caption{\textbf{Comparison of electron-probe intensity reconstruction methods.} \textbf{(a)} Experimental BSE image of a gold nanoparticle
    on carbon and the corresponding Monte Carlo near-point-probe
    response. \textbf{(b)} Two-dimensional probe-intensity estimates
    obtained using GRIP, RL, Wiener, and the Gaussian-constrained
    comparison motivated by Cho \textit{et al.} The RL reconstruction
    used 15 iterations, and the Wiener reconstruction used a constant
    spectral noise-to-signal regularization of $\Gamma(\mathbf k)=3160$. \textbf{(c)} Normalized horizontal and vertical profiles, showing method-dependent current concentration and directional broadening. FWHM characterizes selected profile widths, not the complete two-dimensional current distribution.}
    \label{fig:fig2}
\end{figure*}

The resulting probe maps and orthogonal intensity profiles
(Figure~\ref{fig:fig2}) show substantial method dependence.
GRIP yields horizontal and vertical full widths at half maximum
(FWHMs) of $3.80$ and $3.54~\mathrm{nm}$, respectively, compared
with $11.47$ and $6.76~\mathrm{nm}$ for RL, $15.34$ and
$12.10~\mathrm{nm}$ for Wiener, and $8.97$ and $5.62~\mathrm{nm}$
for the Cho-inspired approach. The alternative reconstructions
therefore give horizontal widths approximately $2.4$--$4.0$
times and vertical widths $1.6$--$3.4$ times those from GRIP.
Differences also occur in directional broadening and peripheral
intensity, rather than in central width alone. Because an
erroneously broadened reconstruction assigns excess image blur
to the electron optics, these differences are consequential for
probe metrology. However, a smaller estimated FWHM is not, by
itself, proof of higher reconstruction accuracy; an independent
physical consistency check is required.

To examine the applicability of GRIP across different SEM operating
conditions, additional experimental BSE images were analyzed at
accelerating voltages of 10 and 20~kV and nominal defocus offsets
of $-2$, $0$, and $+2~\mu\mathrm{m}$, as shown in Figure~S1
(Supporting Information). The corresponding reconstructions reveal
distinct two-dimensional probe-intensity distributions, including
variations in current confinement, spatial elongation, and peripheral
intensity structure. These results illustrate the application of the reconstruction
framework across multiple accelerating-voltage and focusing
conditions without imposing a prescribed analytical probe shape. The observed morphological variations provide a basis
for comparing electron-probe performance under different operating
conditions, although individual intensity features cannot be
uniquely attributed to specific electron-optical aberrations.

\subsection{Physical Validation Against First-Order Electron-Optical Theory}
\label{subsec:theoretical_validation}

We next compare the inferred probe dimensions with the scale
expected from the electron-optical operating conditions.
A conventional first-order estimate combines finite source
brightness ($d_B$), diffraction ($d_D$), spherical aberration
($d_S$), and chromatic aberration ($d_C$) in quadrature:
\begin{equation}
\label{eq:probe-first-order}
 d_{\mathrm{1st}}^2(\alpha)=
 d_B^2(\alpha)+d_D^2(\alpha)
 +d_S^2(\alpha)+d_C^2(\alpha),
\end{equation}
where $\alpha$ is the convergence semi-angle at the specimen.
Increasing $\alpha$ reduces the source-brightness and diffraction
terms but increases the aberration contributions, yielding a
minimum characteristic diameter. This model predicts an
approximate probe scale, not a full intensity distribution.
\begin{figure*}[!t]
    \centering
    \includegraphics[width=0.85\textwidth]{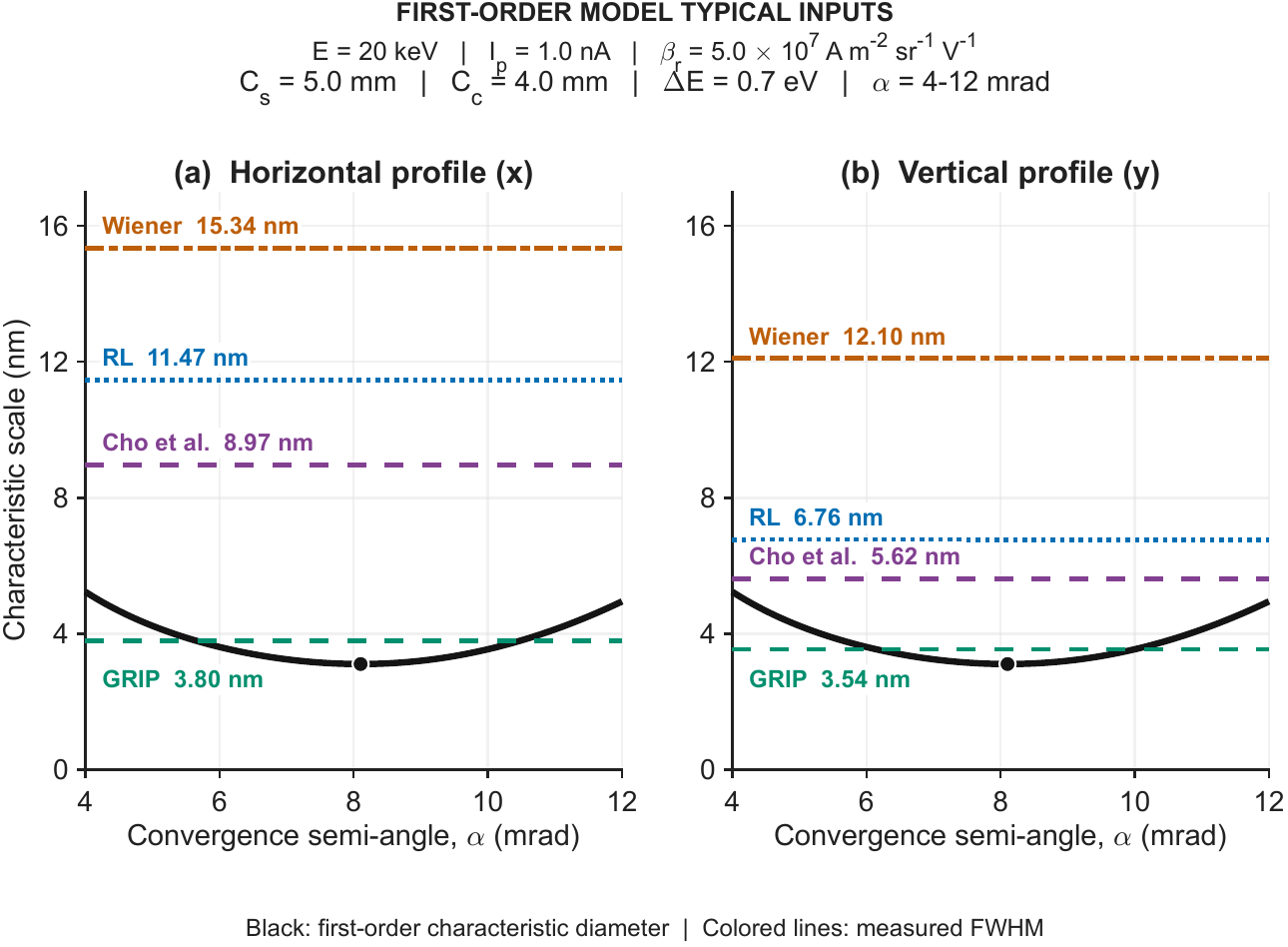}
    \caption{\textbf{Physical consistency of reconstructed probe
    dimensions with first-order electron-optical predictions.}
    The black curve is the model characteristic diameter as a
    function of convergence semi-angle $\alpha$, which was not
    independently measured. The accelerating voltage
    ($20~\mathrm{kV}$), probe current ($1~\mathrm{nA}$), reduced
    brightness ($5\times10^7~\mathrm{A\,m^{-2}\,sr^{-1}\,V^{-1}}$),
    and energy spread ($0.7~\mathrm{eV}$) are based on the
    experimental conditions and source specifications; only
    $C_s=5~\mathrm{mm}$ and $C_c=4~\mathrm{mm}$ are assumed.
    \textbf{(a)} Horizontal and \textbf{(b)} vertical FWHMs of the
    four recovered probes compared with the theoretical curve.
    GRIP gives the smallest widths and lies closest to the
    illustrative theoretical minimum ($\sim3.11~\mathrm{nm}$).
    The theoretical characteristic diameter is not strictly a
    FWHM, so the comparison tests scale consistency rather than
    the fidelity of the full two-dimensional intensity map.}
    \label{fig:fig3}
\end{figure*}
The calculation uses the experimental accelerating voltage
($20~\mathrm{kV}$) and probe current ($1~\mathrm{nA}$), and the
TESCAN MIRA3 Schottky-source specifications for reduced brightness
($B_r=5\times10^{7}~\mathrm{A\,m^{-2}\,sr^{-1}\,V^{-1}}$) and
energy spread ($\Delta E=0.7~\mathrm{eV}$). Only the spherical-
and chromatic-aberration coefficients are assumed,
$C_s=5~\mathrm{mm}$ and $C_c=4~\mathrm{mm}$, respectively.
Since the experimental convergence semi-angle was not independently
measured, $d_{\mathrm{1st}}$ is evaluated as a function of
$\alpha$, rather than at an assigned operating point. For these
parameters, the theoretical curve reaches a minimum near
$3.11~\mathrm{nm}$ at $\alpha\simeq8.1~\mathrm{mrad}$
(Figure~\ref{fig:fig3}).

The GRIP widths ($3.80~\mathrm{nm}$ in $x$ and
$3.54~\mathrm{nm}$ in $y$) are closest to the predicted
few-nanometer scale, whereas all three alternative estimates
are appreciably larger (Figure~\ref{fig:fig3}a,b).
This agreement supports the \emph{physical plausibility} of
the GRIP reconstruction relative to the other methods, but
must not be interpreted as an independent determination of its
accuracy. The model's characteristic diameter is not generally
equivalent to the FWHM of a non-Gaussian probe; moreover, the
unknown $\alpha$ and assumed $C_s$ and $C_c$ prevent a unique
operating-point prediction. Agreement in width also cannot
validate asymmetry, displaced current, or low-intensity tails
in the recovered two-dimensional distribution.

The significance of this distinction extends beyond the choice
of an inverse method. Established SEM performance measures include
image sharpness, FWHM and fractional-current probe diameters
(e.g., $d_{59}$), and image-resolution criteria associated with
Rayleigh and Rose \cite{PostekVladar1998,VladarPostekDavidson1998,
vladar2023limits,YangZouDing2026}. These metrics address useful
but different properties: probe diameters summarize selected
features of incident-current extent, whereas image sharpness
and resolution also depend on the specimen, signal generation,
and detection. Even physically informed sharpness-to-resolution
conversions \cite{YangZouDing2026} ultimately report scalar
performance quantities. None uniquely specifies the spatial
intensity distribution of the incident probe. Two probes with
similar widths may differ substantially in current localization,
directional structure, asymmetry, and peripheral tails.

Our metrological objective is therefore not another scalar
resolution estimate, but the quantitative characterization
of the \emph{complete two-dimensional current distribution}
formed at the specimen. Subject to the limitations of the
forward model and sampling, this distribution is a visual and
measurable description of probe-forming performance that can
be supplemented by physically interpretable shape descriptors.
It does not by itself identify unique underlying aberration
coefficients, but it preserves diagnostic information lost
in a single width or image-sharpness metric. Section~\ref{sec:performance_diagnostics}
examines these distribution-based measures using the experimentally
recovered probes.
\section{Distribution-Based Quantitative SEM Performance Diagnostics}
\label{sec:performance_diagnostics}

The results of Section~\ref{sec:experimental_validation} establish a
physics-informed route to estimating the two-dimensional electron-probe
intensity from experimental backscattered-electron (BSE) images.
Consistency with a first-order electron-optical probe-size estimate
provides a useful physical scale check, but a single diameter does not
determine how the incident current is distributed across the specimen.
The metrological quantity recovered by GRIP is instead the spatial
probe-current distribution itself. This distinction is consequential:
two probes with comparable characteristic widths can differ in the
fraction of current delivered to their central regions, the geometry
of their peripheral current, and the directional bias of that current.
We therefore characterize the experimental reconstructions using three
complementary descriptions: fractional-current containment, grouped
Zernike intensity moments, and the displacement between the centroid
of the concentrated probe core and that of the complete distribution.
Together these measurements retain a direct connection to current
delivery while providing interpretable summaries of spatial morphology.

\subsection{Spatial Current Localization and Fractional-Current Containment}
\label{subsec:distribution_characterization}

Let $p_{ij}\geq0$ denote the fraction of recovered incident probe
current in specimen-plane pixel $(i,j)$, with
$\sum_{i,j}p_{ij}=1$. If the total probe current is $I_p$, the
corresponding current assigned to that pixel is $I_p p_{ij}$.
Consequently, $p_{ij}$ characterizes the spatial delivery of incident
current rather than the apparent sharpness of the recorded BSE image.
The full reconstructed distribution is retained as the primary
metrological result; the quantities developed below are complementary
summaries, not a replacement for that map.

For a prescribed fraction $f$, we define the highest-intensity
current-containment region by
\begin{equation}
\label{eq:probe_containment}
\Omega_f=\{(i,j):p_{ij}\geq\tau_f\},\qquad
\sum_{(i,j)\in\Omega_f}p_{ij}\geq f,
\end{equation}
where $\tau_f$ is the largest attainable threshold satisfying the
specified fraction on the native pixel grid. It is obtained by
ranking the pixels in descending order of intensity and accumulating
their current contributions. The region area is
$A_f=|\Omega_f|\Delta x\Delta y$. The resulting 50\%, 80\%, and
95\% contours are \emph{current-fraction} boundaries, not contours
at 50\%, 80\%, or 95\% of the maximum intensity. Unlike a selected
line-profile FWHM, these regions describe two-dimensional current
localization without assuming a circular, elliptical, or Gaussian
probe. Their boundaries may be elongated, asymmetric, or disconnected.
The thresholding and contour-extraction procedure is detailed in
Section~S2 of the Supporting Information.

\begin{figure*}[!t]
    \centering
    \includegraphics[width=\textwidth]{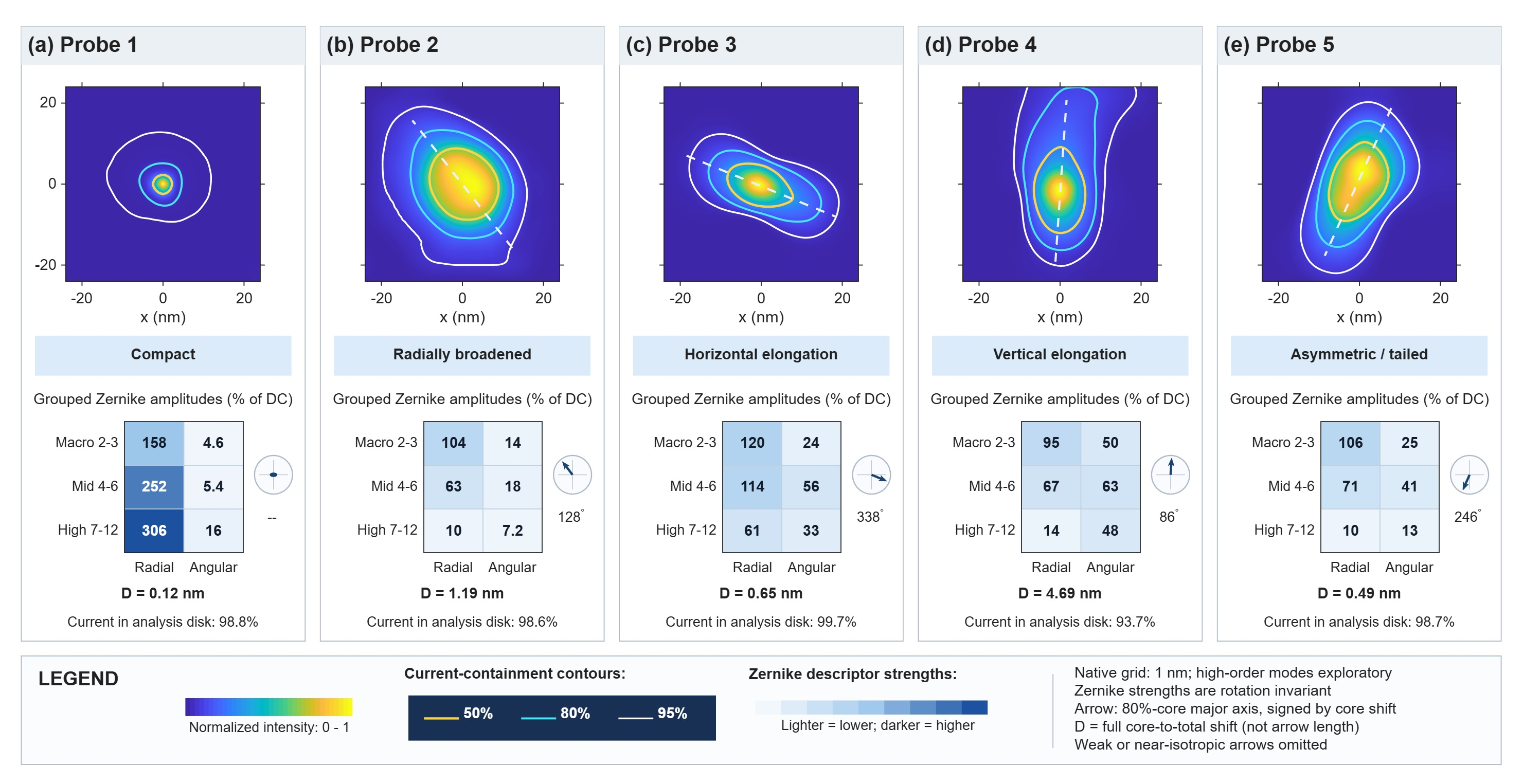}
    \caption{\textbf{Experimental electron-probe current localization,
    morphology, and directional bias.}
    \textbf{(a--e)} Five two-dimensional electron-probe intensity
    distributions reconstructed from experimental SEM measurements,
    illustrating compact, radially broadened, horizontally elongated,
    vertically elongated, and asymmetric/tailed morphologies.
    Upper maps show peak-normalized intensity on common
    specimen-plane coordinates. Gold, cyan, and white isointensity
    lines depict thresholds obtained from native-grid regions
    containing at least 50\%, 80\%, and 95\% of total recovered
    current, respectively; the images are bicubically upsampled
    eightfold for visualization only. For Probe~1, a detached
    peripheral segment of the displayed 95\% isocontour is omitted
    for clarity; numerical thresholds and current calculations
    retain the complete native-grid distribution. Lower matrices
    show grouped real-Zernike intensity-moment amplitudes for radial
    ($m=0$) and angular ($m>0$) structure in the macro ($n=2$--$3$),
    intermediate ($n=4$--$6$), and higher-order ($n=7$--$12$)
    brackets. The values are percentages of the DC modal amplitude,
    not percentages of incident electron current, and use a common
    descriptor color scale. Moments are calculated on the native
    $1~\mathrm{nm}$ grid within a common $23~\mathrm{nm}$ analysis
    disk; the fraction of current within that disk is stated below
    each matrix. The reported $D$ is the magnitude of the
    50\%-core-to-total centroid displacement. The inset arrow is
    aligned with the major axis of the 80\%-current region, with its
    sign selected by the displacement projected onto that axis; it
    is not the exact displacement vector and its length has no
    quantitative meaning. Faint dashed guides indicate the major
    axes where displayed. Direction arrows may be omitted when the
    associated indicators are too small for stable display.
    The descriptors characterize reconstructed morphology, not
    uniquely determined electron-optical aberrations; higher-order
    Zernike amplitudes are exploratory at the available sampling.}
    \label{fig:fig4}
\end{figure*}

Figure~\ref{fig:fig4} compares five experimentally reconstructed
probes exhibiting compact localization, radial broadening,
horizontal elongation, vertical elongation, and asymmetric or tailed
morphology. Their maps are displayed on common specimen-plane
coordinates with intensities normalized to their respective maxima
for visualization only; all containment calculations use the
nonnegative, unit-current-normalized native-grid distributions.
A microscopist can read these contours from the inside outward:
the 50\% region describes the concentrated core, whereas the 80\%
and 95\% boundaries reveal the spatial extent of progressively weaker
current contributions. A compact central region accompanied by a
comparatively extended outer contour identifies current that is
less tightly localized than the central peak alone would suggest.
This current may generate signal away from the nominal probe position
and can therefore influence image contrast, depending on the
specimen response. Quantitative interpretation of the outermost
region nevertheless depends on background treatment, the
reconstruction field of view, and recovery of weak peripheral signal.

\subsection{Grouped Zernike Descriptors of Experimental Probe Morphology}
\label{subsec:grouped_shape_descriptors}

The containment regions describe \emph{where} prescribed current
fractions are located but do not provide a compact characterization
of their radial and angular structure. We therefore evaluate
intensity-weighted moments of the recovered distribution in a common
real Zernike basis
\cite{Teague1980Moments,FlusserSukZitova2009Moments}. For each basis function $Z_{\ell}$, a
DC-normalized moment is
\begin{equation}
\label{eq:probe_zernike_moments}
c_{\ell}=\frac{1}{P_R}\sum_{i,j}p_{ij}\overline Z_{\ell,ij},\qquad
P_R=\sum_{i,j}p_{ij}\overline Z_{00,ij},
\end{equation}

where $\overline Z_{\ell,ij}$ is the basis function averaged over
the native pixel footprint within a circular analysis disk of
radius $R$, centered at the total-current centroid, and
$Z_{00}=1$. Hence $P_R$ is the recovered current within the disk
and $c_{00}=1$. The numerical pixel integration is applied to the
original measurements; interpolation of the displayed images is
not used in computing the moments. 

The real Zernike modes are separated into radial ($m=0$) and
angular ($m>0$) contributions and grouped into three radial-order
brackets, $\mathcal B_1=\{2,3\}$, $\mathcal B_2=\{4,5,6\}$, and
$\mathcal B_3=\{7,\ldots,12\}$. Their grouped amplitudes are
\begin{equation}
\label{eq:probe_grouped_descriptors}
\begin{aligned}
D_b^{\mathrm R}
 &=100\sqrt{\sum_{n\in\mathcal B_b}c_{n0}^{\,2}},\\
D_b^{\mathrm A}
 &=100\sqrt{\sum_{\substack{n\in\mathcal B_b\\m>0}}
 \left[\left(c_{nm}^{\cos}\right)^2+
       \left(c_{nm}^{\sin}\right)^2\right]}.
\end{aligned}
\end{equation}

Only admissible Zernike indices are included in the summations.
The six grouped amplitudes are expressed as percentages of the
constant-mode coefficient, not as percentages of incident probe
current; consequently, values exceeding 100\% are permissible.
The radial amplitudes characterize azimuthally invariant intensity
structure, whereas the angular amplitudes quantify departures
from rotational symmetry across different modal-order ranges.
Because the sine and cosine coefficients are combined in
quadrature, the grouped angular amplitudes are invariant under
rotation and therefore do not encode the absolute orientation
of an asymmetric feature. In particular, rotating a probe by
$180^\circ$ preserves all six grouped amplitudes, even when the
spatial direction of an asymmetric current distribution is
reversed \cite{KhotanzadHong1990Zernike}. This limitation
motivates the complementary direction-sensitive descriptor
introduced in Section~\ref{subsec:core_displacement}.

All five experimental probes are evaluated using a common
analysis disk of radius $R=23~\mathrm{nm}$ and native
$1~\mathrm{nm}$ sampling. The compact probe exhibits angular
amplitudes of 4.65\% and 5.45\% in the lowest two modal-order
brackets, compared with 49.77\% and 62.89\%, respectively,
for the vertically elongated probe. The horizontally elongated
probe also exhibits a substantial intermediate-order angular
amplitude of 55.78\%. These differences demonstrate that
the grouped moments quantitatively capture variations in
spatial morphology evident in the reconstructed intensity
maps without prescribing an analytical probe profile.
However, the descriptors do not uniquely identify the
underlying electron-optical aberrations: each group combines
multiple spatial symmetries, and the measured probe intensity
does not uniquely determine the pupil-phase distribution.

A further limitation is especially relevant to the narrowest
reconstructions. A strongly concentrated, smooth intensity peak can
produce large higher-order \emph{radial} Zernike amplitudes when
represented over a much larger analysis disk; these values are not,
by themselves, evidence of resolved high-frequency ripples.
Moreover, a 3--4~nm-wide probe spans only a few native pixels.
Accordingly, the $n=7$--$12$ amplitudes are treated as exploratory.
The common analysis disk contains 93.69\%--99.72\% of the total
recovered current across the five probes, so normalization to the
\emph{disk} current must also be considered when comparing extended
tails. The grouped descriptors summarize shape under a reproducible
analysis convention; no finite group of moments uniquely specifies
the complete two-dimensional distribution.

\subsection{Directional Current Bias and Core-to-Total Centroid Displacement}
\label{subsec:core_displacement}

The rotation invariance of the grouped amplitudes exposes a
specific diagnostic ambiguity: the amplitudes can indicate that a
probe departs from rotational symmetry without identifying which
side of the concentrated core carries additional current. To retain
this information, we compare the current-weighted centroid of the
complete reconstructed probe, $\boldsymbol\mu$, with that of its
50\%-containment core, $\boldsymbol\mu_{50}$. Writing
$\mathbf r_{ij}=(x_{ij},y_{ij})$, we define
\begin{equation}
\label{eq:probe_core_shift}
\begin{aligned}
\boldsymbol\mu
 &=\sum_{i,j}p_{ij}\mathbf r_{ij},\\
\boldsymbol\mu_{50}
 &=\frac{\sum_{(i,j)\in\Omega_{0.50}}p_{ij}\mathbf r_{ij}}
         {\sum_{(i,j)\in\Omega_{0.50}}p_{ij}},\\
\Delta\mathbf c
 &=\boldsymbol\mu-\boldsymbol\mu_{50},\qquad
D_{\mathrm{ct}}=\|\Delta\mathbf c\|_2.
\end{aligned}
\end{equation}
The scalar $D_{\mathrm{ct}}$, labeled $D$ in
Figure~\ref{fig:fig4}, is expressed in nanometers. It measures the
spatial offset of the total-current centroid relative to the core
centroid, and its vector direction identifies the net current bias
relative to that core. It is \emph{not} an absolute beam-position
measurement or a uniquely identified beam-deflection mechanism.
Because the total-current centroid and 50\%-core centroid can
coincide in a strongly elongated but centrosymmetric distribution,
$D_{\mathrm{ct}}$ must not be interpreted as a measure of all
anisotropy or all departures from centrosymmetry.

For a visually stable direction cue, the inset arrow in
Figure~\ref{fig:fig4} is additionally constrained to the principal
axis of the 80\%-current region. Specifically, with
$P_{80}=\sum_{\Omega_{0.80}}p_{ij}$ and its weighted centroid
$\boldsymbol\mu_{80}$, we calculate
\begin{equation}
\label{eq:probe_major_axis}
\mathbf C_{80}=\frac{1}{P_{80}}
\sum_{(i,j)\in\Omega_{0.80}}p_{ij}
(\mathbf r_{ij}-\boldsymbol\mu_{80})
(\mathbf r_{ij}-\boldsymbol\mu_{80})^{\mathsf T}.
\end{equation}
The eigenvector $\mathbf e_1$ corresponding to the largest
eigenvalue gives the major-axis \emph{orientation}, which alone
has a 180$^\circ$ ambiguity. The arrowhead selects the sign of
$\mathbf e_1$ according to the projection
$\Delta\mathbf c\cdot\mathbf e_1$: it points along the major axis
toward the side favored by the core-to-total displacement.
\emph{The arrow therefore indicates an axis-aligned directional
bias, not the exact direction or magnitude of
$\Delta\mathbf c$.} Its drawn length is arbitrary; the printed
$D$ reports the full two-dimensional centroid-displacement
magnitude. Arrows are suppressed when the displacement, its
major-axis projection, or the axis anisotropy is insufficient for a
stable visual indication under the specified display thresholds.
Those thresholds are graphical choices, not experimental detection
limits.

The five experimental reconstructions illustrate the added
information. The compact probe has a core-to-total displacement of
approximately $0.12~\mathrm{nm}$, whereas the vertically elongated
probe gives approximately $4.69~\mathrm{nm}$; the latter therefore
exhibits a substantially larger offset between its concentrated
core and the complete recovered current distribution. This
comparison describes the reconstructed current, not an
independently calibrated column fault, and its sensitivity to weak
peripheral signal must be assessed before assigning a causal
interpretation. More fundamentally, if an asymmetric distribution
is rotated by 180$^\circ$ about its total-current centroid,
$\Delta\mathbf c$ reverses sign while $D_{\mathrm{ct}}$ and the six
grouped Zernike amplitudes remain unchanged. The direction-sensitive
quantity thus resolves a distinction hidden by the grouped
amplitudes alone, provided that a sufficiently stable asymmetric
centroid displacement exists. The full map is still necessary for
ambiguous or multimodal distributions.

\subsection{From Morphological Diagnostics to Image-Level Consequences}
\label{subsec:practical_diagnostics}

\begin{figure*}[!t]
    \centering
    \includegraphics[width=\textwidth]{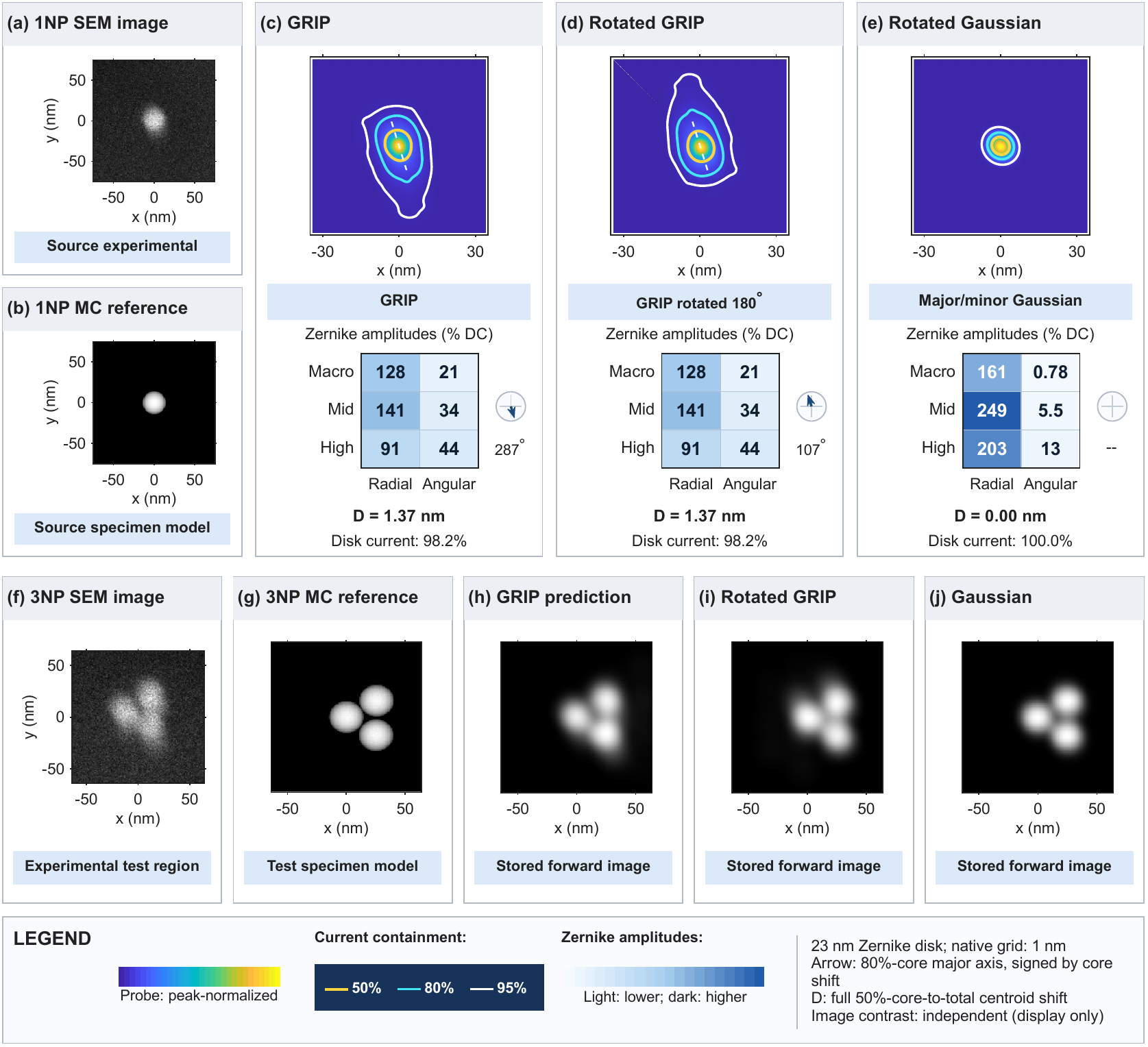}
    \caption{\textbf{Complementary electron-probe diagnostics and
    forward-image comparison of neighboring Au nanoparticles.}
    \textbf{(a,b)} Source-region experimental BSE image of a single
    Au nanoparticle and its near-point-probe MC reference.
    \textbf{(c--e)} Recovered GRIP probe, its $180^\circ$
    rotation, and an elliptical Gaussian constructed from its
    major/minor-axis FWHMs. Peak-normalized probe maps show the
    50\%, 80\%, and 95\% \emph{current-containment} contours in
    gold, cyan, and white, respectively. The accompanying matrices
    give grouped real-Zernike radial and angular amplitudes as
    percentages of the DC modal amplitude, not fractions of
    current, on a common $23~\mathrm{nm}$ analysis disk.
    Both GRIP orientations have the same grouped amplitudes
    and $D=1.37~\mathrm{nm}$; their signed major-axis indicators
    differ by $180^\circ$ ($287^\circ$ versus $107^\circ$).
    The indicator follows the major axis of the 80\%-current
    region, with its sign determined by the projected
    50\%-core-to-total centroid shift; its length does not
    represent $D$.
    \textbf{(f,g)} Experimental BSE image of a separate
    three-nanoparticle region and its specimen-specific MC
    reference. \textbf{(h--j)} Corresponding stored forward images
    for the GRIP, rotated-GRIP, and Gaussian representations.
    Panels are contrast-scaled independently for display;
    their comparison illustrates spatial BSE morphology and
    does not constitute an absolute photometric error ranking.}
    \label{fig:fig5}
\end{figure*}
The purpose of the distribution-based measurements is to make the
reconstructed probe interpretable to an SEM user without reducing it to
another single measure of width. The 50\%, 80\%, and 95\% containment
regions show how much of the incident current is confined to the core
and how far the remaining current extends. Grouped Zernike amplitudes
summarize the strengths of radial and non-axisymmetric intensity
structure within a common analysis disk. The 80\%-current principal
axis identifies a direction of elongation, while the core-to-total
centroid displacement quantifies a different property: the net bias of
current relative to the concentrated core. These descriptors must be
read together with the original two-dimensional map, because an
elongated but centrosymmetric probe may have negligible centroid shift,
and a concentrated smooth peak can have substantial higher-order radial
moments without containing resolved intensity ripples.

The distinction between \emph{shape magnitude} and \emph{direction} is
particularly important. Summing the squared cosine and sine Zernike
coefficients gives rotation-invariant grouped amplitudes; a probe and
its $180^\circ$-rotated counterpart are therefore indistinguishable by
those six numbers. Their full intensity maps remain distinct, however,
and a measurable core-to-total current bias reverses under the
rotation. The signed major-axis indicator supplements the grouped
amplitudes by retaining this directional distinction. It is an
axis-constrained indication of the direction favored by the centroid
shift, not the centroid-displacement vector itself or an estimate of a
particular aberration. Section~\ref{sec:predictive_validation} uses this
controlled rotation to demonstrate the information gained by combining
rotation-invariant descriptors with a directional measurement.

The physical significance of these differences depends on the
specimen: current outside the brightest part of the probe can
contribute BSE signal from nearby features, and an asymmetric
current distribution can change where neighboring responses overlap.
A descriptor difference cannot uniquely identify defocus,
stigmation, drift, or a lens aberration, nor does it by itself
establish that one probe is better. The next section therefore asks
a more concrete question: how do the distinct distributions in
Figure~\ref{fig:fig5}, including two that have the same grouped
Zernike amplitudes, affect the appearance of a separate
three-nanoparticle region?

\section{Spatial Consequences of Electron-Probe Morphology for SEM Image Formation}
\label{sec:predictive_validation}

A probe-size estimate condenses current localization into a single
number. Section~\ref{sec:performance_diagnostics} instead showed that
a reconstructed probe contains distinct information about current
containment, non-axisymmetric structure, and directional bias. The
critical question is whether these quantities describe features of
the probe that also matter in a measured SEM image. We examine this
question through forward images of neighboring Au nanoparticles,
comparing the recovered GRIP distribution with its $180^\circ$
rotation and a major/minor-FWHM-matched Gaussian (Figures~\ref{fig:fig5}
and~\ref{fig:fig6}). The first comparison isolates a change of
orientation without a change in grouped Zernike amplitudes; the
second tests what is lost when an irregular current distribution is
replaced by a smooth, width-based model.

\subsection{Probe Reconstruction and Three-Nanoparticle Forward Comparison}
\label{subsec:heldout_prediction}

The experimental image of a single Au nanoparticle and its
near-point-probe Monte Carlo (MC) BSE reference are shown in
Figure~\ref{fig:fig5}a,b. The reconstructed GRIP current distribution
in Figure~\ref{fig:fig5}c is obtained from this source region using
the constrained inverse formulation in
Eq.~\eqref{eq:sem-inverse-tgv}. The separate three-nanoparticle
(3NP) experimental region (Figure~\ref{fig:fig5}f) is not used in
that inversion. Its MC reference (Figure~\ref{fig:fig5}g) models
the expected BSE response of the three-particle arrangement under
near-point illumination, rather than treating the particles as
binary geometrical masks. The forward images associated with the
three probe representations are shown in
Figure~\ref{fig:fig5}h--j.

For a normalized probe model $p_M$, the forward image follows the
same specimen-dependent image-formation approximation developed in
Section~\ref{sec:framework}:
\begin{equation}
\label{eq:heldout_forward_three_models}
I_{\mathrm{pred}}^{(M)}
=a\,\mathcal S\!\left\{
S_{\mathrm{MC}}^{(3\mathrm{NP})}\otimes p_M
\right\}+b,
\quad M\in\{\mathrm{G},\pi,\mathrm{E}\},
\end{equation}
where $\mathrm G$ denotes GRIP, $\pi$ its $180^\circ$ rotation,
and $\mathrm E$ the elliptical Gaussian; $a$, $b$, and
$\mathcal S$ are the signal gain, offset, and acquisition-sampling
operator. This formulation makes the role of the probe explicit:
for a given MC specimen response, changing the probe changes the
predicted spatial distribution of BSE intensity. The displayed
images are independently contrast-scaled for visualization, so
visual agreement tests image morphology rather than absolute
signal-calibrated predictive accuracy. A strict quantitative
transfer test additionally requires verified correspondence of
the source and forward-model kernels, matched acquisition
conditions, and consistent photometric calibration and registration.

\subsection{Why Shape Magnitude Must Be Accompanied by Direction}
\label{subsec:three_probe_models}

Figure~\ref{fig:fig5}c--e presents three complementary
representations of probe current: the recovered GRIP intensity
$p_{\mathrm G}$; the same intensity rotated by $180^\circ$,
$p_{\pi}=\mathcal R_{\pi}\{p_{\mathrm G}\}$; and a Gaussian
$p_{\mathrm E}$ with principal-axis directions and major/minor
FWHMs derived from the recovered probe. On the sampled grid,
the Gaussian is represented by
\begin{equation}
\label{eq:major_minor_gaussian}
\begin{aligned}
p_{\mathrm E}(\mathbf r)
&=\frac{1}{Z}\exp\!\left[-\frac12
\sum_{q=1}^{2}
\frac{[(\mathbf r-\mathbf r_0)\cdot\mathbf e_q]^2}
{\sigma_q^2}\right],\\
\sigma_q&=\frac{d_q^{\mathrm{FWHM}}}{2\sqrt{2\ln2}},
\end{aligned}
\end{equation}
where $\mathbf e_q$ are orthogonal major/minor directions,
$\mathbf r_0$ is the Gaussian center, and $Z$ gives unit
integrated current on the discrete grid. The Gaussian preserves
selected widths and the orientation of an elliptical core but
not the independently varying peripheral structure of $p_{\mathrm G}$.
\begin{figure*}[!t]
    \centering
    \includegraphics[width=\textwidth]{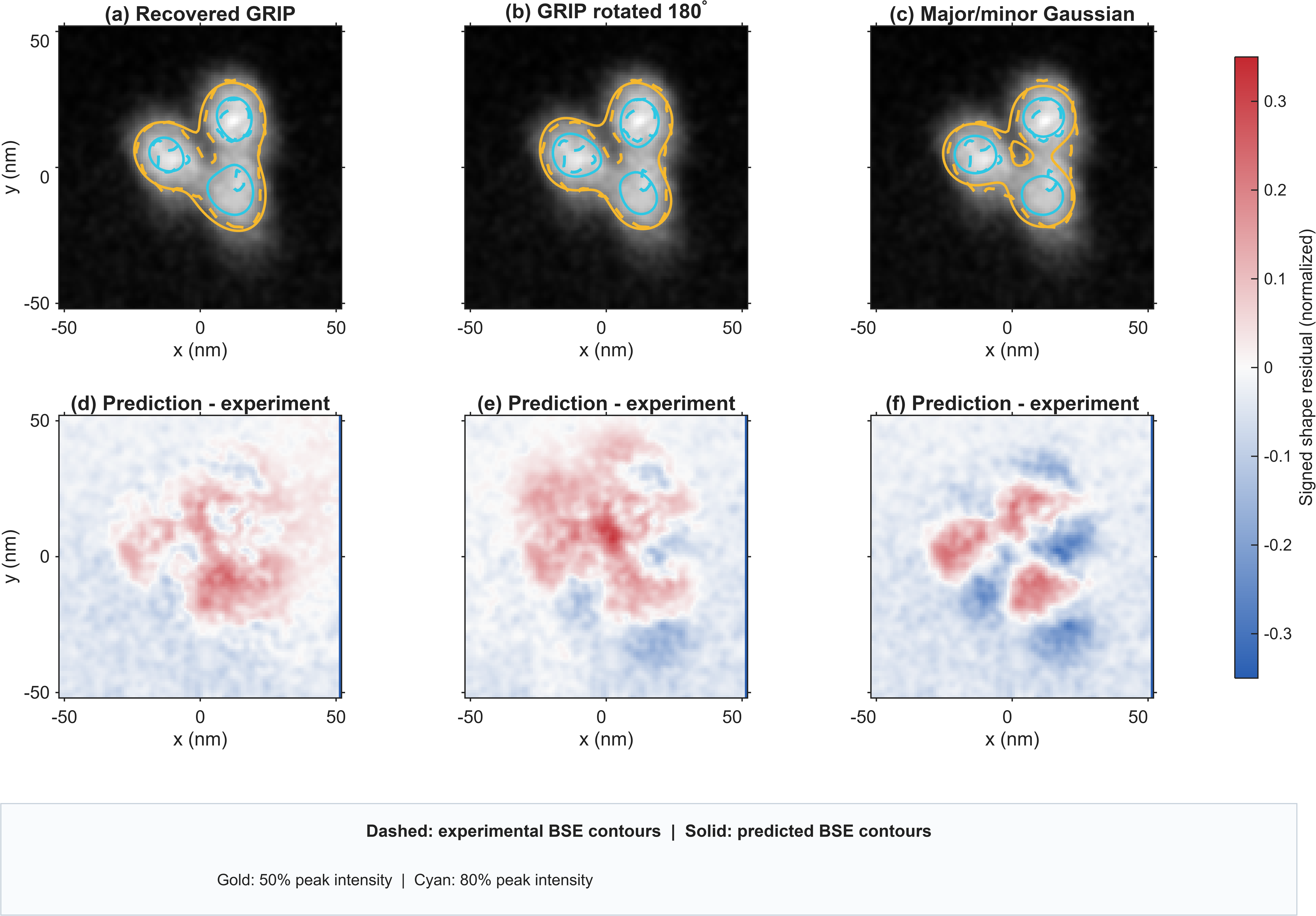}
    \caption{\textbf{Spatial assessment of three-nanoparticle
    BSE contrast using alternative probe distributions.}
    \textbf{(a--c)} The experimental BSE image overlaid with
    experimental (dashed) and predicted (solid) contours for the
    GRIP, $180^\circ$-rotated GRIP, and major/minor-axis Gaussian
    representations, respectively. Gold and cyan indicate 50\%
    and 80\% of the respective background-corrected peak BSE
    intensities; these are image \emph{isointensity} contours,
    not fractional-current containment regions. One translation
    obtained from the 3NP MC-reference-to-experiment registration
    is used for all predictions.
    \textbf{(d--f)} Corresponding signed, model-minus-experiment
    image-shape residuals, shown with identical color limits.
    The images are background-corrected, lightly smoothed, and
    independently peak-normalized. Residuals therefore show
    spatial differences in normalized BSE morphology rather
    than absolute calibrated signal errors.}
    \label{fig:fig6}
\end{figure*}

The original and rotated GRIP maps provide a particularly direct
\emph{diagnostic demonstration}. Their grouped Zernike amplitudes
are identical to the displayed precision: macro radial/angular
$128/21$, intermediate $141/34$, and higher-order $91/44$,
all expressed relative to the constant Zernike mode. They also
have the same core-to-total centroid-displacement magnitude,
$D_{\mathrm{ct}}=1.37~\mathrm{nm}$. Neither these six magnitudes nor
$D_{\mathrm{ct}}$ alone can distinguish the two distributions.
By contrast, the signed principal-axis directions are
$287^\circ$ for GRIP and $107^\circ$ after rotation: an exact
$180^\circ$ reversal. Because the sign is selected by the
projection of the core-to-total centroid displacement onto the
80\%-current major axis [Eq.~\eqref{eq:probe_major_axis}], this
indicator distinguishes which \emph{end of that axis} is favored
by the displaced current. It does not represent the exact
angle or length of the two-dimensional centroid-shift vector.

This example establishes the respective roles of the measurements:
the grouped Zernike amplitudes describe the \emph{strength and
spatial-order content} of radial and angular variations; the signed
axis resolves a direction that their quadrature magnitudes
necessarily discard; and the full current map retains the
underlying two-dimensional structure. The Gaussian in
Figure~\ref{fig:fig5}e has a vanishing centroid displacement and
smaller grouped angular amplitudes, consistent with its smooth,
centrosymmetric construction. Its substantial radial amplitudes
are not indicators of poor quality or resolved high-frequency
artifacts. In particular, the $n=7$--$12$ moments remain
exploratory at the native $1~\mathrm{nm}$ sampling.

\subsection{What the Three-Nanoparticle Image Reveals}
\label{subsec:predictive_fidelity}

The experimental 3NP image in Figure~\ref{fig:fig5}f contains
three bright nanoparticle responses that are not fully separated:
their signals overlap within a relatively diffuse and
nonuniform envelope. The GRIP-associated forward image
(Figure~\ref{fig:fig5}h) retains more of this connected,
spatially extended appearance than the width-based Gaussian
prediction (Figure~\ref{fig:fig5}j), which displays more compact,
clearly separated bright maxima and weaker apparent contrast in
parts of the interparticle region. The GRIP-derived tail and
peripheral structure therefore provide a physically plausible
explanation for why a forward image can show spatial overlap
that a compact Gaussian representation does not reproduce as
readily. This is a comparison of \emph{observed image features},
not a unique attribution of their origin to a particular
probe aberration.

The rotated-GRIP prediction (Figure~\ref{fig:fig5}i) provides
an equally important control. It also retains appreciable
broadening and overlap because its radial and angular intensity
structure and current-containment statistics are unchanged by
rotation. Nevertheless, the distribution of predicted intensity
around and between the three particles changes with the
orientation of the asymmetric probe. That is why the distinction
between $287^\circ$ and $107^\circ$ is not merely graphical:
the signed directional diagnostic captures information omitted by
the grouped amplitudes, while the full map is required to predict
how the redistribution interacts with a particular specimen.
Neither these qualitative observations nor the fact that the
original probe matches some features more closely establishes
which kernel is most accurate in an absolute, calibrated sense.

\subsection{Spatial Contours and Residuals: Localizing the Differences}
\label{subsec:spatial_prediction}

Figure~\ref{fig:fig6} tests the spatial interpretation of
Figure~\ref{fig:fig5} more explicitly. A common translational
registration \cite{ZitovaFlusser2003Registration}, determined between the 3NP MC reference and the
experimental BSE image, is applied to the model predictions.
In the upper panels (Figure~\ref{fig:fig6}a--c), dashed experimental
and solid predicted isointensity curves show the regions exceeding
50\% (gold) and 80\% (cyan) of each image's
\emph{background-corrected peak BSE intensity}. These image-level
thresholds are distinct from the 50\%, 80\%, and 95\%
\emph{probe-current containment} regions shown in
Figures~\ref{fig:fig4} and~\ref{fig:fig5}.

The overlays reveal model-dependent differences in the extent and
connection of the bright particle responses. In particular, the
Gaussian's more localized predicted peaks give a different
pattern of contour overlap and separation from the broader
GRIP-derived forward images. The lower panels
(Figure~\ref{fig:fig6}d--f) further display signed image-shape
residuals,
\begin{equation}
\label{eq:shape_residual}
\Delta_M^{\mathrm{shape}}(x,y)
=\widetilde I_{\mathrm{pred}}^{(M)}(x,y)
-\widetilde I_{\mathrm{exp}}^{(3\mathrm{NP})}(x,y),
\end{equation}
where each tilde denotes background correction, light smoothing,
and independent peak normalization. The same diverging color
scale is used for all three residual maps. The more organized
regions of positive and negative residual near individual
particles in the Gaussian comparison make visible where the
smooth width-matched model distributes contrast differently
from experiment; the two GRIP-derived maps show other,
orientation-dependent mismatch patterns. These residual maps
thus indicate \emph{where} each model differs and \emph{how} those
differences are distributed, without turning a visual comparison
into a claim of lowest absolute error.

Taken together, Figures~\ref{fig:fig5} and~\ref{fig:fig6}
provide the image-level reason for retaining the combined
metrology of Section~\ref{sec:performance_diagnostics}. A beam
width alone cannot specify asymmetric peripheral current; grouped
Zernike amplitudes quantify spatial structure but cannot indicate
its orientation; and the signed major-axis cue distinguishes
oppositely directed centroid biases even at identical grouped
amplitudes. The complete reconstructed map then connects those
measurable properties to the predicted spatial BSE response.
Because the displayed forward images and residuals use independent
contrast normalization, these findings establish a
\emph{morphological comparison}, not a calibrated ranking of
reconstruction accuracy. Quantitative transfer claims require
verified probe-kernel provenance, matched SEM conditions, and
common signal calibration and registration.

\section{Conclusion}
\label{sec:conclusion}

We have presented a physics-informed approach to electron-probe
metrology that uses conventional SEM BSE images and a
specimen-specific Monte Carlo response to estimate the full
nonnegative, normalized two-dimensional current distribution at
the specimen. GRIP reconstructs this distribution without assuming
an analytical beam profile. Comparison with alternative inversion
methods and first-order electron-optical estimates provides a
physical-scale consistency check; measurements acquired under
several operating conditions demonstrate that the procedure can
resolve changes in recovered morphology. These tests establish
reconstruction plausibility and diagnostic applicability, not a
unique experimental ground truth for every feature of the probe.

The resulting metrological description has a practical advantage
for SEM users. Fractional-current contours identify where
specified portions of incident current are delivered; grouped
Zernike moments describe the strengths of radial and angular
structure within a reproducible analysis disk; and the
core-to-total displacement quantifies a preferential bias of
current away from the central core. The signed principal-axis
indicator adds direction to the otherwise rotation-invariant
moment amplitudes. In a controlled $180^\circ$ comparison, both
GRIP orientations have identical grouped amplitudes and the
same $1.37~\mathrm{nm}$ centroid-displacement magnitude, yet their
indicators differ by $180^\circ$. This shows concretely why
widths, moment magnitudes, and direction must be distinguished,
and why none replaces the original two-dimensional intensity map.

The forward-image comparison of three neighboring nanoparticles
connects this metrology to specimen contrast. The GRIP-associated
prediction retains a more diffuse, interconnected signal envelope
than the compact major/minor-axis Gaussian; rotating the GRIP
probe changes the directional distribution of the predicted
contrast even though its grouped moments remain unchanged.
Image isointensity overlays and signed residual maps show where
these models reproduce or depart from the experimental spatial
pattern. Because the displayed data are independently normalized,
they support morphological comparisons rather than a claim of
superior absolute prediction error. The reconstruction also remains
conditional on adequate specimen modeling, stable acquisition,
and the assumed image-formation operator; its intensity map
cannot uniquely diagnose individual electron-optical aberrations.

The advance is therefore not a replacement for established
sharpness or resolution measurements, or a new universal
probe-quality score. It is a quantitative and visually
interpretable description of \emph{where} incident current is
concentrated, \emph{how} it spreads, \emph{which direction} its
asymmetry favors, and \emph{how} those properties affect the
spatial contrast of a specimen. Such information gives an
electron microscopist a more complete basis for comparing
probe-forming states and understanding image behavior than a
characteristic beam width alone.

\bmsubsection*{Author Contributions}

\textbf{Kevin Mogere Nyaburi} and \textbf{Surya Kamal} contributed
equally to this work. \textbf{Kevin Mogere Nyaburi} generated
comparative electron-probe reconstructions using Richardson--Lucy,
Wiener, and other deconvolution approaches and contributed to the
preparation of figure data and results. \textbf{Surya Kamal} led
the original manuscript drafting, quantitative analysis, physical
interpretation, integration of the Zernike shape descriptors, and
preparation of the manuscript figures. \textbf{Harshkumar Prajapati}
proposed the use of Zernike moments for probe-intensity
characterization and contributed to analysis discussions and
manuscript review and editing. \textbf{Richard K. Hailstone}
provided research support and reviewed and edited the manuscript.
All authors participated in scientific discussions and critical
review of the manuscript.

\bmsubsection*{Acknowledgments}

The authors acknowledge the institutional research
facilities and resources that supported this work.

\bmsubsection*{Conflicts of Interest}
The authors declare no conflicts of interest.

\bmsubsection*{Data Availability Statement}

The data supporting the findings of this study are
available from the corresponding author upon
reasonable request.

\bmsubsection*{Declaration of Generative AI Use}

OpenAI ChatGPT was used to assist with manuscript
organization, writing and language
refinement, and the development and refinement of
MATLAB code for data analysis and visualization.
The authors take full responsibility for the
scientific accuracy, experimental results,
interpretations, and final manuscript content.

\bibliography{wileyNJD-Chicago}

\bmsubsection*{Supporting Information}

Supporting Information includes reconstructions across selected
accelerating-voltage and defocus conditions (Figure~S1) and the
numerical procedure for fractional-current containment contours
(Section~S2).


\end{document}


\thispagestyle{fancy}

{\LARGE\bfseries Supporting Information\par}
\vspace{8mm}
{\Large\bfseries \SIMainTitle\par}
\vspace{6mm}
{\normalsize\bfseries \SIAuthors\par}
\vspace{3mm}
{\normalsize \SIAffiliations\par}
\vspace{9mm}
\hrule
\vspace{5mm}

\section{Electron-Probe Reconstruction Across SEM Operating Conditions}
\label{sec:si_conditions}

\begin{figure}[!htbp]
\centering
\includegraphics[width=\linewidth]{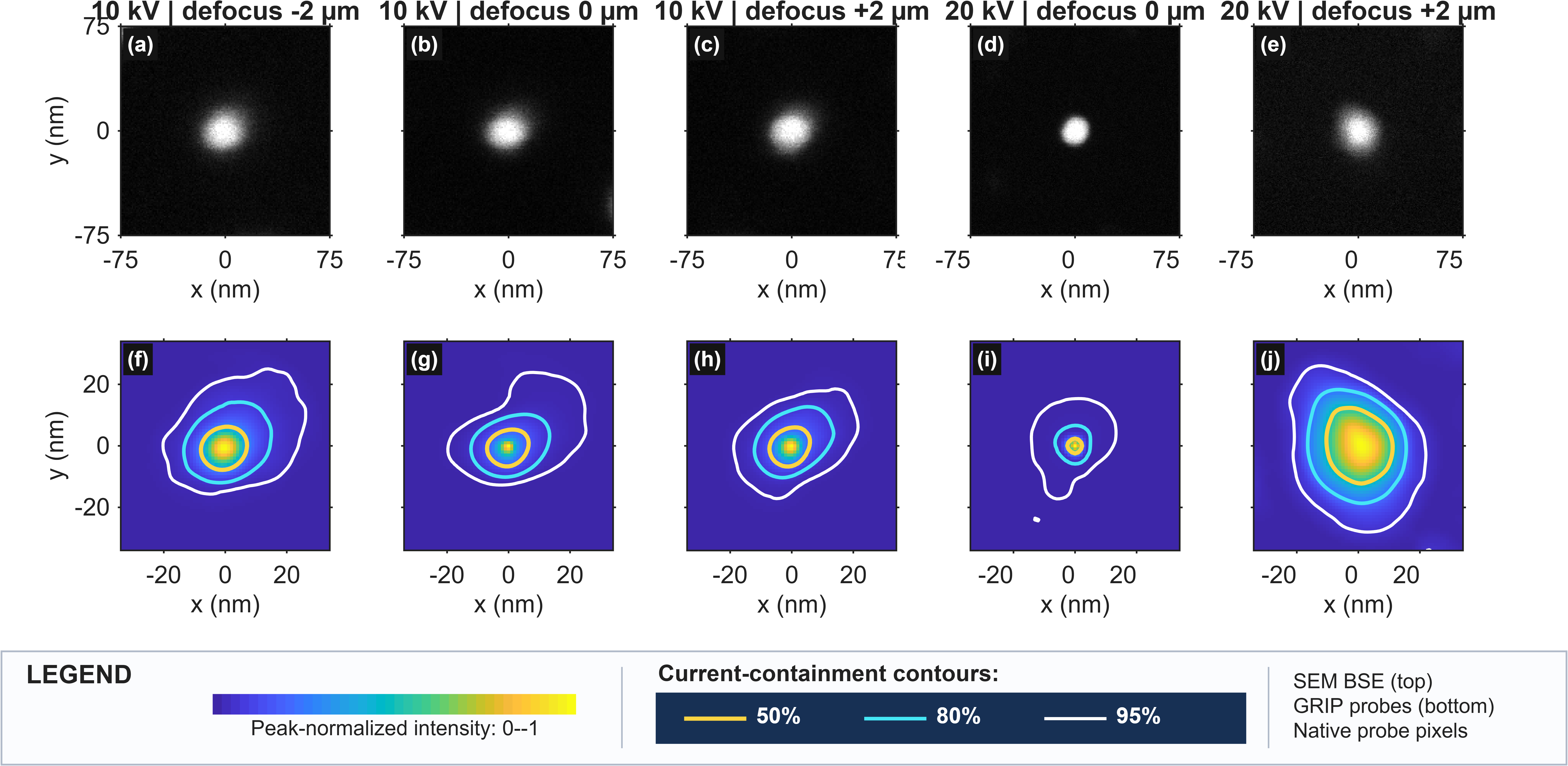}
\caption{\textbf{Experimental nanoparticle imaging and GRIP probe reconstruction across accelerating voltage and defocus.}
\textbf{(a--e)} Experimental SEM backscattered-electron images at
(a) 10~kV, $-2~\mu\mathrm{m}$;
(b) 10~kV, $0~\mu\mathrm{m}$;
(c) 10~kV, $+2~\mu\mathrm{m}$;
(d) 20~kV, $0~\mu\mathrm{m}$; and
(e) 20~kV, $+2~\mu\mathrm{m}$ nominal defocus.
\textbf{(f--j)} Corresponding two-dimensional probe-current intensity
distributions reconstructed using GRIP.
The upper-row fields of view are $150\times150~\mathrm{nm}^{2}$.
Probe images are independently peak-normalized for visualization;
the gold, cyan, and white contours enclose 50\%, 80\%, and 95\%
of the reconstructed total probe current, respectively.
Spatial differences among the reconstructions are not assigned to a
unique electron-optical aberration.}
\label{fig:S1}
\end{figure}

The applicability of the Generalized Regularized Inverse Probe Reconstruction
(GRIP) procedure was examined using experimental nanoparticle images obtained
at two electron-beam accelerating voltages and multiple nominal defocus
settings. Figure~\ref{fig:S1} presents five representative conditions:
10~kV at $-2$, $0$, and $+2~\mu\mathrm{m}$ defocus, and 20~kV at
$0$ and $+2~\mu\mathrm{m}$ defocus. The images and recovered probe maps
are displayed in corresponding columns to facilitate direct comparison
of their spatial structures across these settings.

The experimental image panels are plotted in specimen-plane coordinates
with a centered field of view of $150\times150~\mathrm{nm}^{2}$.
The lower panels show the corresponding two-dimensional probe-intensity
estimates on physical specimen-plane coordinates. The probe maps are scaled
to their respective intensity maxima only for display; the 50\%, 80\%, and
95\% contours are obtained from the normalized, nonnegative probe-current
distributions. Each contour bounds a highest-intensity region containing the
specified fraction of the reconstructed total current, to the accuracy
allowed by the discrete sampling. The same current-fraction definitions are
used for all five reconstructions.

The reconstructed profiles differ in core localization, directional spread,
and low-intensity peripheral structure. These observations demonstrate
that the GRIP procedure can be applied to images acquired under the
illustrated instrument conditions and that the resulting two-dimensional distributions
exhibit differences in spatial current localization and morphology. Because the nominal focus
settings and accelerating voltage are varied together across the complete
set, the figure provides a cross-condition illustration; it does not,
on its own, isolate a unique aberration, quantify absolute reconstruction
accuracy, or establish a calibrated dependence of probe size on defocus.

\FloatBarrier

\section{Calculation of Fractional-Current Containment Contours}
\label{sec:si_current_containment}

The contours superimposed on the reconstructed electron-probe maps in
Figure~\ref{fig:S1} and Figure~4 of the main manuscript represent
\emph{fractional-current containment}, rather than fixed percentages of
peak intensity. Each contour is constructed from the recovered
nonnegative two-dimensional probe-current distribution on its original
specimen-plane sampling grid, without assuming a Gaussian or another
parametric probe profile.

Let $\widehat p_{ij}$ be the reconstructed probe intensity at pixel
$(i,j)$, where the grid has uniform physical spacings $\Delta x$ and
$\Delta y$. The pixel weights are first made nonnegative and normalized
so that their sum equals unity:
\begin{equation}
\label{eq:si_probe_normalization}
q_{ij}=\max(\widehat p_{ij},0),\qquad
p_{ij}=\frac{q_{ij}}{\displaystyle\sum_{m,n}q_{mn}},\qquad
\sum_{i,j}p_{ij}=1.
\end{equation}
Here $p_{ij}$ denotes the fraction of reconstructed probe current
assigned to pixel $(i,j)$. Because the image pixels have equal area,
normalizing the recovered intensity values by their sum is equivalent
to normalizing the discretized current distribution. The denominator
must be positive. The stated fractions refer to current \emph{within
the reconstructed image support}; any current outside that support
cannot be inferred from these contours.

For a target containment fraction $f\in\{0.50,0.80,0.95\}$, the
$N$ normalized pixel values are sorted in descending order,
$p_{(1)}\ge p_{(2)}\ge\cdots\ge p_{(N)}$. Their cumulative-current
fraction and the first index reaching the prescribed fraction are
\begin{equation}
\label{eq:si_containment_threshold}
C_k=\sum_{\ell=1}^{k}p_{(\ell)},\qquad
k_f=\min\{k:C_k\ge f\},\qquad
\tau_f=p_{(k_f)}.
\end{equation}
The current-containment region is then defined by the corresponding
intensity superlevel set:
\begin{equation}
\label{eq:si_containment_region}
\Omega_f=\{(i,j):p_{ij}\ge\tau_f\},\qquad
F_f=\sum_{(i,j)\in\Omega_f}p_{ij}\ge f.
\end{equation}
Thus, the 50\%, 80\%, and 95\% regions are obtained by the same
ranking and cumulative-summation procedure, with only the target
fraction $f$ changed. This definition selects the highest-intensity
pixels carrying at least the requested fraction of total recovered
current; it does not impose a circular radius or a fixed fraction of
the peak signal. The achieved fraction $F_f$ generally exceeds $f$ by a discrete
pixel increment; if several pixels share the threshold value,
all are included in $\Omega_f$, potentially increasing the excess.

To display the spatial boundary of each region, an isointensity
contour is drawn at the threshold $\tau_f$ in specimen-plane
coordinates. For visualization, the intensity map and threshold can
both be divided by the same peak intensity without changing the
contour position. The displayed contour location may be interpolated
between image samples, but the thresholds are determined \emph{before}
any display-only interpolation or upsampling. Consequently, a smooth
plotted contour is an approximate graphical boundary of the
native-pixel containment region; it should not be interpreted as an
exact continuous-domain current integral. Depending on the recovered
probe morphology, a containment boundary may be elongated, irregular,
or composed of multiple disconnected loops.

The contour colors are kept consistent across the main and
supplementary figures: gold, cyan, and white designate 50\%, 80\%,
and 95\% current containment, respectively. These percentages describe
\emph{integrated current}, not 50\%, 80\%, or 95\% of the maximum
intensity. In particular, the peripheral 95\% contour provides a
visual indication of current distributed away from the central peak,
subject to the finite field of view, background treatment, and
accuracy of the recovered low-intensity structure.